\documentclass[11pt]{article}

\usepackage[preprint]{acl}

\usepackage{times}
\usepackage{latexsym}
\usepackage[T1]{fontenc}
\usepackage[utf8]{inputenc}
\usepackage{microtype}
\usepackage{inconsolata}
\usepackage{graphicx}
\usepackage{booktabs}
\usepackage{multirow}
\usepackage{amsmath}
\usepackage{amssymb}
\usepackage{enumitem}
\usepackage{xcolor}
\usepackage{array}
\usepackage{tabularx}
\usepackage{xspace}
\usepackage{placeins}
\usepackage{float}
\usepackage{tcolorbox}
\usepackage{tikz}
\usepackage{listings}
\usepackage[capitalise,noabbrev]{cleveref}
\tcbuselibrary{skins,breakable,listings}
\usetikzlibrary{arrows.meta,fit,positioning}

\newcommand{\Description}[1]{}

\definecolor{agA}{HTML}{3A6F97}
\definecolor{agB}{HTML}{1B9A83}

\setlist{nosep,leftmargin=*}
\newcommand{\method}{\textsc{Agentic-Grep}\xspace}
\newcommand{\best}[1]{\textbf{#1}}
\newcommand{\second}[1]{\underline{#1}}

\DeclareRobustCommand{\internshipmark}{\tikz[baseline=-.45ex,x=.85ex,y=.85ex]{
  \draw[line width=.08ex] (0,0) -- (1,1) (0,1) -- (1,0);
  \foreach \x/\y in {.5/.12,.12/.5,.88/.5,.5/.88}
    \fill (\x,\y) circle[radius=.08ex];
}}

\title{\method: Grep-Centric Context Management with Feedback-Trained Reranking for Software Issue Localization}
\author{Yicheng Tao$^{1}$\thanks{This work was conducted during the author's internship at Bosch Research North America.}
  \quad Jun Araki$^{2}$ \quad Lukas Lange$^{2}$ \\
  $^{1}$Carnegie Mellon University, Pittsburgh, Pennsylvania, USA \\
  $^{2}$Bosch Research North America, Sunnyvale, California, USA \\
  \small\texttt{yichengtao@cmu.edu} \quad
  \texttt{Jun.Araki@us.bosch.com} \quad
  \texttt{Lukas.Lange@de.bosch.com}}

\hypersetup{
  pdftitle={Agentic-Grep: Grep-Centric Context Management with Feedback-Trained Reranking for Software Issue Localization},
  pdfauthor={Yicheng Tao, Jun Araki, Lukas Lange}
}

\begin{document}
\begingroup
  \renewcommand{\fnsymbol}[1]{\internshipmark}
  \maketitle
\endgroup

\begin{abstract}
Software issue localization is essential to bug repair, and coding agents are
increasingly capable of performing it through iterative repository search and
code inspection. Traditional code retrieval-augmented generation (RAG)
must build an index for each repository and update it as code changes,
which incurs substantial overhead. Instead, agentic code retrieval
commonly runs grep directly on the current working tree, so searches
reflect edits without index maintenance. However, grep returns unranked results that can
introduce substantial irrelevant context and increase token consumption.
We propose \method, a grep-centric retrieval framework
with trajectory-aware context management and feedback-trained reranking. It generates candidates with grep, then uses
the current trajectory context to prioritize matches, optionally expand
evidence, and account for code already shown in earlier turns. To prioritize
results that help the agent at its current step rather than relying on
query--code relevance alone, we train the reranker using feedback from
subsequent views, edits, tests, and patches. On LocBench, \method cuts
estimated cost to 40.3\% of plain grep's and model calls by 42.2\% while
achieving the highest NDCG among evaluated agents; on SWE-bench Verified,
it resolves the most issues with 10\% fewer tokens than plain grep. These results show that trajectory-aware ranking makes grep
more effective and economical by reducing irrelevant and repeated
context.
\end{abstract}

\section{Introduction}
Effective software issue repair depends on locating the files and functions
that need inspection or modification. Coding agents such as
SWE-agent~\cite{yang2024sweagent}, OpenHands~\cite{wang2025openhands}, and
Claude Code~\cite{anthropic2026sdk} increasingly carry out this localization
as part of an iterative workflow: they search and inspect code, make edits,
and use test feedback to decide where to look next. The retrieval interface
therefore shapes both which locations an agent considers and how many
context tokens it spends finding them.

\begin{figure}[t]
  \centering
  \includegraphics[width=\columnwidth]{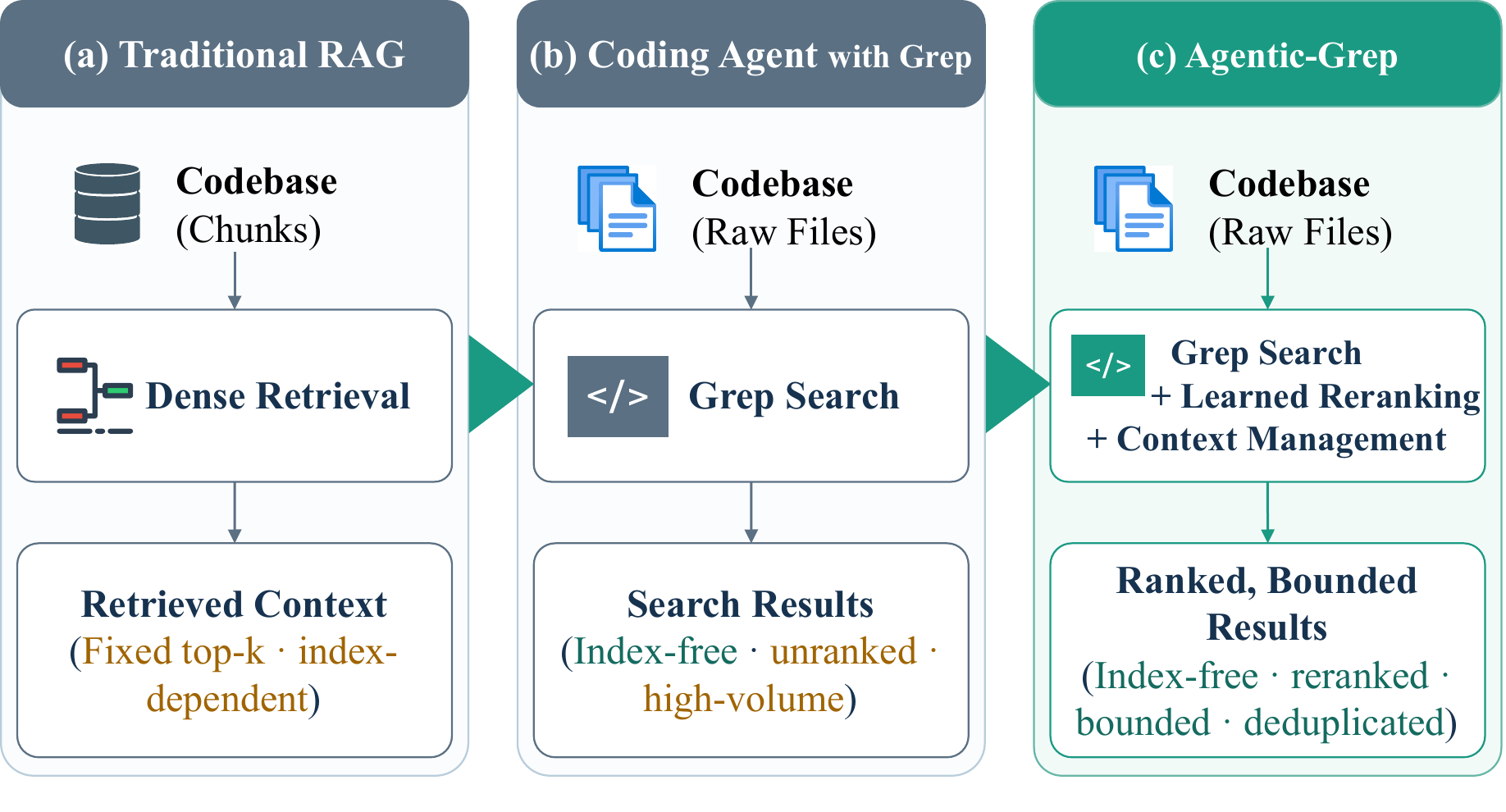}
  \caption{Repository retrieval during repair. Code RAG incurs index setup
  and update costs; grep avoids indexing but can return many unranked
  matches that consume agent context. \method ranks grep matches and reveals
  a bounded set first.}
  \Description{Three-column comparison of traditional RAG over code chunks, a coding agent using grep over raw files, and Agentic-Grep using grep plus neural reranking to return optionally expanded context.}
  \label{fig:paradigm}
\end{figure}

Traditional code retrieval-augmented generation (Code RAG) systems, such
as ReACC~\cite{lu2022reacc}, RepoCoder~\cite{zhang2023repocoder}, and
Repoformer~\cite{wu2024repoformer}, retrieve code from a corpus prepared in
advance. Applying such retrieval to a new or changing repository requires
constructing or refreshing its searchable representation, adding setup and
maintenance overhead. Grep instead searches the current working tree
directly. It is index-free, observes uncommitted edits immediately, and
its exact lexical matching is well suited for locating identifiers
commonly mentioned in software issues. Its results, however, are not
ranked by their usefulness to the agent's current task and require
further filtering and interpretation by the agent. Figure~\ref{fig:paradigm} contrasts these approaches.

Moreover, broad grep queries can return irrelevant matches, while later
searches may repeat code the agent has already seen. These outputs consume
context and may force compaction, which can omit useful
details~\cite{anthropic2026context,openai2026codexloop}. Using a separate
compaction agent requires additional model calls, introducing token and
latency overhead. Adding a generic semantic reranker can improve
query--code relevance. Prior work finds that code retrieval models can
rely heavily on surface textual features~\cite{gupta2025sacl}.
Query--code relevance alone, however, does not explicitly account for the
agent's current trajectory or previously viewed code.
An effective retrieval tool for coding agents should therefore preserve the agent's
control over queries while limiting the tokens consumed by the
evidence it returns.

To address these challenges, we introduce \method, a grep-centric
retrieval framework with feedback-trained reranking. It combines
grep with trajectory-aware ranking to preserve access to the current
working tree while directing the agent's limited context toward useful
evidence. By limiting search output and shortening repeated code, it
reduces the token cost of repository exploration.
Furthermore, we train the reranker using downstream trajectory feedback
to align ranking with usefulness for subsequent agent actions. Later
views, edits, tests, and patches provide supervision signals about how
retrieved evidence is used during repair.

We evaluate \method on software issue localization and end-to-end repair,
measuring both task performance and retrieval cost.
On LocBench~\cite{chen2025locagent}, \method achieves the highest NDCG
at all three localization levels at 40.3\% of the estimated cost of a
plain-grep agent, with 42.2\% fewer model calls on average.
On SWE-bench Verified~\cite{jimenez2024swebench,openai2024verified}, it
achieves the highest resolution among the evaluated configurations,
resolving 60.4\% of issues versus 59.0\% for the plain-grep agent
at lower estimated cost.
Ablations show that ranked retrieval with optional expansion and
cross-turn deduplication reduces token use while maintaining localization
accuracy, and that trajectory-feedback training further improves
localization.

Our contributions are threefold:
\begin{itemize}
  \item \method, a grep-centric framework that uses trajectory context to rank
  and bound search evidence while preserving the agent's control over queries.
  \item A method for training the reranker from downstream repair-trajectory
  feedback to prioritize evidence useful for subsequent agent actions.
  \item A controlled evaluation of localization, repair, and retrieval cost,
  with ablations of context management and reranker training.
\end{itemize}

\section{Background and Related Work}
We review three areas relevant to \method: repository-level code retrieval,
grep-based retrieval for coding agents, and ranking supervision from
downstream feedback. \method combines grep with context management that ranks,
bounds, and deduplicates search results, and trains its reranker using
trajectory feedback.

\subsection{Code Retrieval and Software Issue Localization}\label{sec:related_work_code_retrieval}
Code retrieval ranks code snippets by their relevance to a query,
typically a natural-language description of the desired functionality,
and is commonly evaluated on code search
benchmarks~\cite{husain2019codesearchnet,huang2021cosqa,li2025coir}.
Dense code retrieval uses learned embeddings to retrieve semantically
related code beyond exact lexical matches~\cite{tao2025racgsurvey}. When
these embeddings are indexed, keeping retrieval current requires updating
the indexed representations of changed code~\cite{wang2026greprag}.
Code retrieval also supplies context for repository-level code
generation~\cite{tao2025racgsurvey}: existing approaches combine lexical
and semantic search~\cite{lu2022reacc}, refine queries using
intermediate completions~\cite{zhang2023repocoder}, and control when
retrieval is needed or how much context is retained for
generation~\cite{wu2024repoformer,zhang2025hcp,zhang2025coderag}.

In software issue repair, retrieval supports issue localization: identifying
the files, modules, or functions to inspect or modify given a natural-language
issue description. Existing approaches use repository graphs or learned
issue--location rankings to identify candidate
locations~\cite{chen2025locagent,reddy2025swerank,reddy2025swerankplus}.
Coding agents integrate localization with code inspection, editing, and
testing~\cite{yang2024sweagent,zhang2024autocoderover,wang2025openhands}.
\method improves the evidence supplied within this loop by ranking grep
matches and managing how much code enters the agent's context.

\subsection{Grep-Based Retrieval for LLM Agents}
Grep-like tools search files directly through lexical pattern matching,
allowing agents to refine queries and inspect matches over successive
steps~\cite{li2026dci}. Searching the working tree reflects edits without
maintaining a repository index. Exact matching is particularly useful
for locating identifiers and their definitions or usages across
files~\cite{wang2026greprag}.
Recent work improves both how agents search and how retrieved evidence
enters context. More broadly, keyword search~\cite{subramanian2025keyword}
and logical queries over an inverted-index
backend~\cite{zeng2026logical} give agents explicit control over retrieval
constraints. Trained search policies improve multi-step exploration and evidence
discovery~\cite{sutawika2026codescout,salemi2026grepseek}. Other approaches
reduce noisy or redundant context through lexical reranking, structural
deduplication, or task-aware code
pruning~\cite{wang2026greprag,liu2026swepruner}. Rather than training agents
to use grep more effectively, \method explores how to design and train a
grep tool better suited to coding agents.

\subsection{Learning to Rank from Downstream Feedback}
Code rankers are commonly trained for query--code relevance, e.g., on
curated contrastive pairs~\cite{suresh2025cornstack} or with
semantically augmented code~\cite{gupta2025sacl}. Supervision can also
come from the task that consumes retrieved code: code-completion
retrievers learn from the likelihood of generating target code with
retrieved context~\cite{wang2024rlcoder}, while issue-localization models
construct issue--location labels from resolved issues and their code
changes~\cite{reddy2025swerank}. These signals capture query--code
relevance, completion context, or repair locations, but not how search
results are used over a repair trajectory.

Work on agentic search derives passage supervision from answer outcomes
and from subsequent browsing and
reasoning~\cite{liu2026agenticr,zhou2026lrat}. \method uses downstream repair
feedback to train a trajectory-aware reranker for grep results.

\section{Method}
\begin{figure*}[t]
\centering
\includegraphics[width=0.92\textwidth]{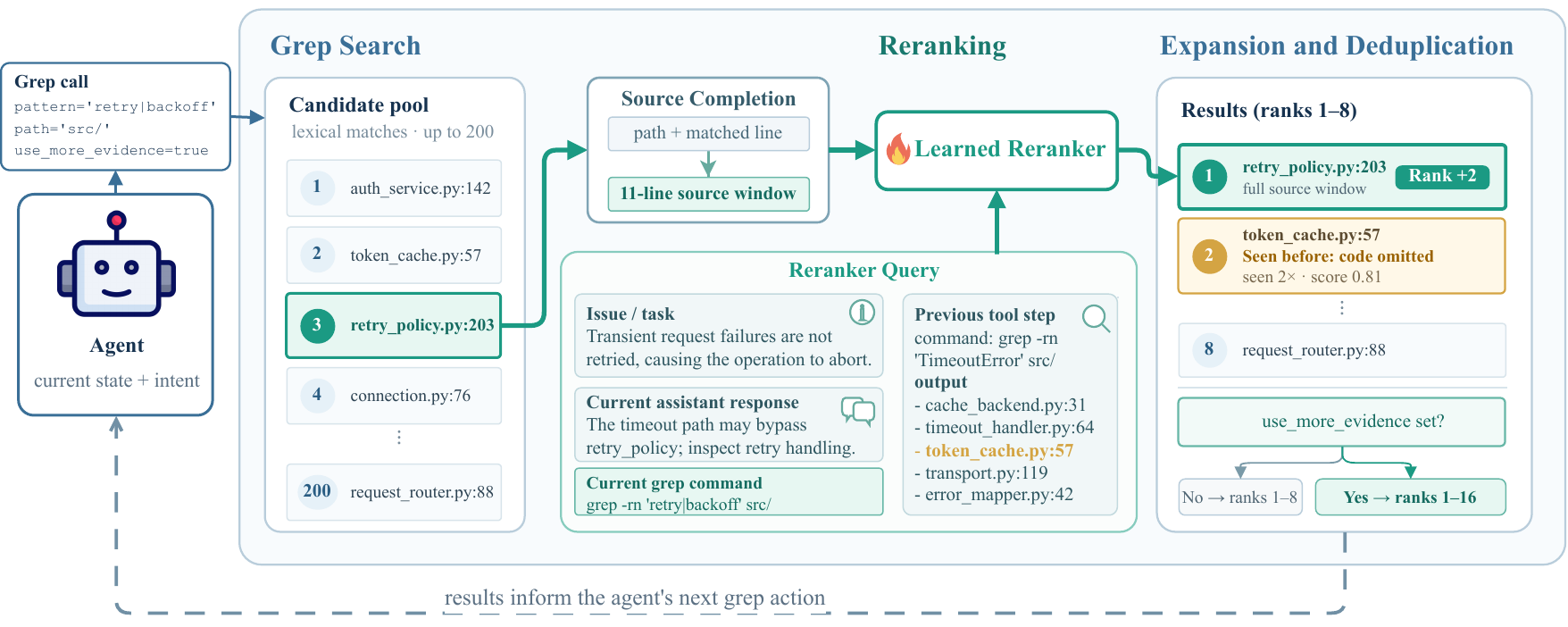}
\caption{Online \method workflow. Grep generates matches;
source completion expands each match into a candidate with its source
window; and a lightweight reranker scores the candidates against the
agent's trajectory, placing those most useful for subsequent repair
actions first. The tool returns eight results by default or sixteen when the agent requests
expansion in the call, and shortens
previously shown code.}
\Description{An agent issues a grep search over the live working tree.
Candidate source windows and trajectory context are scored by the
reranker. The tool returns bounded ranked results, supports expansion,
and marks repeated code.}
\label{fig:workflow}
\end{figure*}

\method is a retrieval framework that replaces the agent's grep search,
whether exposed as a tool or run as a shell command: the agent writes
grep patterns as usual, and \method reranks the matches using the
agent's trajectory context, so that code relevant to the next repair
step appears first, and deduplicates code the agent has already seen
(Section~\ref{sec:context-management}). We further train its reranker on
historical repair trajectories (Section~\ref{sec:feedback-learning}).
Figure~\ref{fig:workflow} shows the workflow.

\subsection{Grep-Centric Context Management}
\label{sec:context-management}
\paragraph{Trajectory-aware ranking.}
Grep is agnostic to the agent's task: it returns every lexical match,
ordered by file location rather than by relevance to what the agent is
trying to find. Ranking
these matches by usefulness therefore requires knowing why the search was
issued. We thus condition the reranker on the agent's trajectory rather
than on the grep pattern alone.

We call each grep invocation by the agent a \emph{grep action}. For the
grep action at step $t$, the agent chooses the pattern and search scope,
and the grep tool collects up to 200 \emph{matches} (output lines) from
the current working tree, truncating the rare larger
results.\footnote{In our two full LocBench runs of \method, 2.2\% of the
15{,}105 grep actions matched more than 200 candidates.}
Each match becomes a \emph{candidate}, forming
the \emph{candidate pool}
$C_t=\{d_{t,1},\dots,d_{t,n_t}\}$ before reranking, where $j$ indexes
candidates and $n_t\le 200$. \method then reranks $C_t$ to surface the
candidates most likely to be useful for subsequent repair actions.

The reranker receives a single query $q_t$ constructed from the issue
description, the preceding assistant--tool--observation turn, the current
assistant response, and the current grep command. The query thus combines
the overall task with the agent's current search intent. Conditioning on
recent interaction allows the same grep pattern to receive different
rankings as the agent's goal changes.

Each candidate $d_{t,j}$ is derived from the $j$-th match. It
contains the file path, line number, and chunk metadata, with the matched
line expanded to its surrounding \emph{source window}
(\emph{source completion}).
This gives the reranker local source context beyond the lexical match.
Figure~\ref{fig:prompt} in Appendix~\ref{app:reranker-inputs} shows a
concrete query--candidate pair for a cache-invalidation search.
The reranker $f_{\theta}$ scores each candidate, and candidates are
ranked in descending order of score:
\begin{equation}
 s_{t,j}=f_{\theta}(q_t,d_{t,j}).
\end{equation}
We use Qwen3-Reranker-0.6B~\cite{zhang2025qwen3embedding} as the base
reranker, which is lightweight enough to score the full candidate pool on
every grep action, yet strong enough to improve localization once trained
(Section~\ref{sec:reranker-ablation}). These scoring inputs are separate from the output shown
to the agent: expanding every candidate for ranking does not place the
entire pool in the agent's context.

\paragraph{Bounded output and deduplication.}
\label{sec:expansion-dedup}
Although every candidate is scored, only a short prefix of the ranking,
the \emph{results}, enters the agent's context. By default, each grep action returns ranks
1--8. When the agent anticipates that these will be insufficient, it can
set an expansion flag in the same call to receive ranks 1--16 instead.
Expansion is thus decided when the grep action is issued, not through a
separate follow-up request. This keeps the default token cost of each
grep action small while letting the agent request more results when needed.
We do not let the agent request an arbitrary number of results: in our
ablation, this costs more tokens without improving localization
(Section~\ref{sec:context-ablation}).

Successive grep actions often overlap, so the same candidate can
resurface across turns. To avoid showing it twice, the tool tracks each
candidate by a canonical chunk identifier. A candidate's source window is
shown only on its first exposure; later occurrences are replaced by a concise repeat note giving
its location, how many times it was shown before, and its current rank
and score (Appendix~\ref{app:reranker-inputs}). The agent can still
reopen any location with a file view. All grep actions run directly on the
live working tree, so no repository index must be built or synced with
the agent's edits.

\subsection{Trajectory Feedback Learning}
\label{sec:feedback-learning}
Since the agent sees only the top eight results by default, ranking
quality largely determines which code reaches it. Off-the-shelf
rerankers score generic relevance and cannot anticipate which candidate
the agent will inspect, edit, or patch next. We therefore train the
reranker on historical repair trajectories, where the actions following
each grep action reveal which code was actually needed, providing supervision without
manual labels.

We mine OpenHands trajectories from three public corpora of
issue-resolution runs: SWE-rebench OpenHands~\cite{trofimova2025openhandstrajs},
Open-SWE-Traces~\cite{ahmad2026openswetraces}, and SWE-Hero
OpenHands~\cite{ahmad2026swezerotohero}. Each trajectory contains the
issue, every assistant message, tool call, and observation, and the
final patch. For each historical grep action, we reconstruct its candidate pool and
the trajectory context available when it was issued, i.e., the same
query and candidates the reranker would see online. All repositories in LocBench and
SWE-bench are removed before mining. Extraction, decontamination, and
dataset statistics are detailed in Appendix~\ref{sec:traj-processing}.

\paragraph{Feedback signals.}
\label{sec:feedback-signals}
Supervision labels come from what the agent does after a grep action. Each later action
touches specific source locations: a file view covers a line range, an
edit or the final patch changes particular lines, and a test command
names particular functions. We match these locations against the
candidate pool of each earlier grep action; a candidate that matches
receives that action as a \emph{feedback signal}. Each label is thus tied to
one grep action and supervises the ranking of its candidate pool. We use
four types of feedback signals (Table~\ref{tab:feedback-signals}).
Patch and edit signals mark code the agent changed, while view and test
signals mark code it inspected or targeted.

\begin{table}[H]
\centering
\footnotesize
\setlength{\tabcolsep}{3pt}
\renewcommand{\arraystretch}{1.08}
\caption{Feedback signals used for trajectory mining.}
\label{tab:feedback-signals}
\begin{tabularx}{\columnwidth}{@{}l>{\raggedright\arraybackslash}X@{}}
\toprule
Signal & Condition \\
\midrule
Patch $P$ & Final patch contains the candidate line. \\
Edit $E$ & A later replacement edit contains the candidate line. \\
View $V$ & Later file view covers the candidate location. \\
Test $T$ & Test/symbol selector references the candidate. \\
\bottomrule
\end{tabularx}
\end{table}

\begin{samepage}
\paragraph{Feedback attribution.}
\label{sec:feedback-attribution}
A candidate may receive several signals that differ in strength and
timing. We aggregate them into a single feedback score. For candidate
$d\in C_t$, let $\mathcal{E}(d)$ be its linked signals and
$\kappa(e)\in\{P,E,V,T\}$ the type of signal $e$. We assign
\begin{equation}
\label{eq:feedback-score}
 u(d)=\sum_{e\in\mathcal{E}(d)}
 \frac{w_{\kappa(e)}}{1+\lambda\Delta(e)},
\end{equation}
\end{samepage}
where $w_{\kappa(e)}$ weights the reliability of signal type
$\kappa(e)$, $\Delta(e)$ counts the messages between the grep action and
the signal, and $\lambda$ controls how quickly delayed signals are
discounted. Patch and edit signals receive larger weights because they
link code to the repair more directly than views or test references.
Final-patch signals use $\Delta(e)=0$ because the patch is an outcome
rather than a timed event. Weights and the decay rate are in
Appendix~\ref{app:reranker-training}.

\paragraph{Pair construction.}
We convert feedback scores into training pairs, favoring label
precision over coverage. First, we keep only grep actions in which one
candidate's score clearly dominates all others
(Appendix~\ref{sec:dominant-positives}); when several candidates receive
comparable support, there is no unambiguous target. We further require a
sufficiently large candidate pool, which excludes trivial searches, and
an executable source line as the positive, which excludes non-code
targets. Second, we pair this positive with candidates that the base
reranker ranks above it, so training targets the base reranker's
errors (Appendix~\ref{sec:pair-construction}). Each training pair
$(q_i,d_i^+,d_i^-)$ thus consists of the query $q_i$ of a grep action, its
positive candidate $d_i^+$, and a hard negative $d_i^-$ from the same
candidate pool, so each pair teaches which candidate to prioritize within
a single grep action.

\paragraph{Action-balanced learning.}
\label{sec:action-balanced}
For each pair $(q_i,d_i^+,d_i^-)$, we use a cached multiple-negatives
ranking loss. Let $s_i(d)=f_\theta(q_i,d)$, $s_i^+=s_i(d_i^+)$, and
$\mathcal{N}_i$ contain the hard negative and in-batch negatives. The
per-pair loss at temperature $\tau$ is
\begin{equation}
\begin{aligned}
 \ell_i&=-\log\frac{\exp(s_i^+/\tau)}{Z_i},\\
 Z_i&=\exp(s_i^+/\tau)
 +\sum_{d\in\mathcal{N}_i}\exp(s_i(d)/\tau).
\end{aligned}
\end{equation}
We minimize the weighted average $\mathcal{L}=\sum_i w_i\ell_i/\sum_i w_i$.
The weights $w_i$ of all pairs from the same grep action sum to a fixed
action-level mass, so grep actions that yield many pairs do not dominate
training. Grep actions whose positive has only view signals receive less
mass than those with patch, edit, or test signals, reflecting the weaker link between
viewing code and using it in a repair. Input examples, trajectory
parsing, and pair-selection rules are in
Appendix~\ref{app:method-details}; training and serving settings are in
Appendix~\ref{app:reranker-training}.

\section{Experimental Setup}
\label{sec:experimental-setup}

\subsection{Benchmarks and Metrics}
We evaluate localization on LocBench v1~\cite{chen2025locagent}, which
contains 560 tasks, and end-to-end repair on SWE-bench
Verified~\cite{jimenez2024swebench,openai2024verified}, which contains 500
human-validated issues. On LocBench, we report strict accuracy, abbreviated Acc in tables, and
NDCG at three levels with cutoffs File@5, Module@10, and Function@10;
Accuracy requires all gold locations to appear among the top-$k$
results. Ablations use
random-100, a fixed subset of 100 tasks shared across settings. On
SWE-bench Verified, we report the fraction of issues whose patches pass
the evaluation tests. On both benchmarks, we also measure estimated LLM
cost, token use, and the numbers of model and tool calls.

\subsection{Baselines and Common Protocol}
On LocBench, the single-pass baselines are BM25~\cite{robertson2009bm25},
dense retrieval with OpenAI text-embedding-3-large~\cite{openai2024embedding}
and Qwen3-Embedding-8B~\cite{zhang2025qwen3embedding}, Qwen3 dense retrieval
followed by reranking, and SweRank~\cite{reddy2025swerank}. The
agent-based baselines run the same agent with different search tools:
plain grep, denoted \emph{Grep Only}; grep truncated to its first eight
matches, denoted \emph{Grep Only (Top-8)}; and Qwen3 dense search. On SWE-bench
Verified, we compare \method with Grep Only, BM25 Search, Qwen3 Dense
Search, and SweRank followed by one-shot patch generation.

All agent-based settings use the OpenHands~\cite{wang2025openhands}
scaffold. Unless otherwise noted, agent and patch-generation calls use
\texttt{gpt-5.4-mini} with high reasoning effort. Agents have a budget of
20 steps on LocBench and 50 turns on SWE-bench Verified. To isolate
retrieval differences, all repair runs share a lightweight prompt that
discourages environment setup, builds, and full test-suite runs. Indexed
search uses function-level chunks prepared before the trajectory starts,
whereas grep searches the current working tree. Cost estimates use
API-reported tokens at list prices without caching discounts and exclude
reranker compute. Appendix~\ref{app:experimental-details} details
configurations and metrics, and Appendix~\ref{app:prompts} the prompts
and tool templates.

\section{Results}

\subsection{LocBench Localization Performance}
Table~\ref{tab:locbench-full} reports results on all 560 LocBench tasks.
Traditional retrievers do not run an agent and therefore have no cost
entry.

\begin{table*}[t]
\centering
\footnotesize
\setlength{\tabcolsep}{3pt}
\renewcommand{\arraystretch}{1.08}
\caption{LocBench results on all 560 tasks. Acc and NDCG are percentages;
cost is estimated USD per task. Bold marks the best value in each column and
underlining the second best.}
\label{tab:locbench-full}
\begin{tabular*}{\textwidth}{@{\extracolsep{\fill}}lrrrrrrr@{}}
\toprule
Method &
\multicolumn{2}{c}{File@5} &
\multicolumn{2}{c}{Module@10} &
\multicolumn{2}{c}{Function@10} &
Cost \\
\cmidrule(lr){2-3}\cmidrule(lr){4-5}\cmidrule(lr){6-7}
& Acc & NDCG & Acc & NDCG & Acc & NDCG & (\$/task) \\
\midrule
\multicolumn{8}{@{}l}{\textbf{Traditional}} \\
BM25 Sparse Retrieval & 55.36 & 48.00 & 47.68 & 40.87 & 33.39 & 31.58 & -- \\
OpenAI Dense Retrieval & 70.36 & 62.58 & 62.86 & 52.84 & 46.61 & 39.79 & -- \\
Qwen3 Dense Retrieval & 82.50 & 75.97 & 73.21 & 67.00 & 57.50 & 53.45 & -- \\
Qwen3 Dense + Rerank (0.6B) & 81.61 & 74.03 & 74.82 & 65.79 & 58.21 & 52.59 & -- \\
SweRank~\cite{reddy2025swerank} & \second{85.18} & 84.24 & \best{78.57} & 78.05 & 69.29 & 70.52 & -- \\
\midrule
\multicolumn{8}{@{}l}{\textbf{OpenHands Agent}} \\
Grep Only & 84.20 & \second{85.06} & 75.72 & \second{79.41} & 68.58 & \second{72.69} & 0.293 \\
Grep Only (Top-8) & 84.82 & 84.47 & 75.54 & 78.56 & 67.50 & 71.80 & \second{0.243} \\
Qwen3 Dense & 84.64 & 84.73 & 76.96 & 78.86 & \best{70.36} & 71.88 & 0.553 \\
\method & \best{85.89} & \best{86.42} & \second{77.14} & \best{80.30} & \second{70.00} & \best{74.18} & \best{0.118} \\
\bottomrule
\end{tabular*}
\end{table*}

\begin{figure}[t]
\centering
\includegraphics[width=\columnwidth]{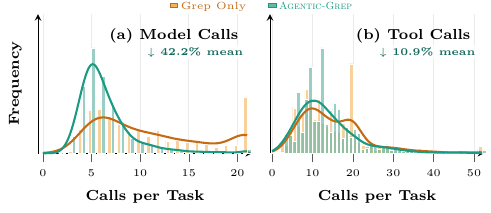}
\caption{Per-task model and tool calls for Grep Only and
\method on LocBench. Bars show counts and curves show smoothed
distributions.}
\Description{Two side-by-side panels compare Grep Only and Agentic-Grep.
The left panel shows model calls per task and the right panel shows tool calls
per task; both Agentic-Grep distributions shift toward fewer calls.}
\label{fig:locbench-call-distributions}
\end{figure}

\method achieves the best NDCG at all three levels and the best file-level
accuracy at \$0.118 per task, 40\% of the cost of Grep Only. Grep Only is
already a strong localizer, with higher NDCG than SweRank, the strongest
traditional retriever. Its cost, however, comes from long result lists
that the agent reads in full, often seeing the same code more than once.
Grep Only (Top-8) lowers the cost but also lowers module- and function-level
scores, because the first eight matches in grep order are often not the
relevant ones. \method instead chooses top-eight results reranked by learned relevance, lets the agent request more, and shortens repeated code, which
improves NDCG while reducing cost further.
Figure~\ref{fig:locbench-call-distributions} shows the effect on agent
behavior: with \method, tasks average 42\% fewer model calls and
fewer tool calls.

The indexed baselines show a different trade-off. The Qwen3 Dense agent
achieves the highest function-level accuracy, suggesting that dense
retrieval helps when the issue and the code use different vocabulary.
However, it costs 1.9 times as much as Grep Only and requires pre-built
vector indexes, which occupy 53\,GB for the 560 tasks. SweRank is a strong
single-pass localizer, especially at the module level, but it does not
take part in the agent's search-and-read loop. \method keeps the
advantages of grep, needing no index and searching the live working tree,
and adds learned ranking on top. Its reranking, expansion, and
deduplication operate on any candidate list, so they could also be
applied to a sparse or dense index; we leave this to future work.

\subsection{End-to-End Issue Resolution}
We next test whether better localization leads to more resolved issues on
SWE-bench Verified. Table~\ref{tab:swe-main} reports the results.

\begin{table}[!htbp]
\centering
\footnotesize
\setlength{\tabcolsep}{2pt}
\renewcommand{\arraystretch}{1.08}
\caption{SWE-bench Verified results. Tokens are totals over the 500
tasks; cost is estimated USD per task. Bold marks the best agent result.}
\label{tab:swe-main}
\begin{tabular*}{\columnwidth}{@{\extracolsep{\fill}}lrrr@{}}
\toprule
Method & \shortstack[r]{Resolved\\(\%)} & \shortstack[r]{Tokens\\(M)} & \shortstack[r]{Cost\\(\$/task)} \\
\midrule
SweRank + One-Shot & 27.4 & 7.26 & 0.030 \\
\midrule
Grep Only & 59.0 & 213.7 & 0.353 \\
BM25 Search & 59.0 & 263.0 & 0.406 \\
Qwen3 Dense Search & 58.2 & 305.1 & 0.495 \\
\method & \best{60.4} & \best{192.7} & \best{0.319} \\
\bottomrule
\end{tabular*}
\end{table}

\method resolves 60.4\% of the tasks, the highest among all settings,
while using 10\% fewer tokens than Grep Only. Good single-pass
localization alone does not yield good repair: SweRank is the strongest
traditional retriever on LocBench, yet passing its locations to a single
patch-generation call resolves only 27.4\% of the tasks. Replacing grep
with indexed search does not help either: BM25 Search resolves as many
tasks as Grep Only at higher cost, and Qwen3 Dense Search resolves fewer.
During repair, the agent revises its hypothesis through inspection,
edits, and tests. Loosely related results cost extra turns to rule out,
and a pre-built index does not reflect the edits the agent makes along
the way.

\method keeps grep's live view of the working tree and changes which
matches the agent sees first. The trained reranker places the code the
agent is likely to act on at the top, and optional expansion keeps
lower-ranked results available when needed. On LocBench, \method also
improves function-level NDCG over Grep Only, the level at which the agent
decides where to edit. The gain in resolution is modest at seven tasks;
the main end-to-end benefit is that \method reaches this resolution with
fewer tokens.

\subsection{Reranker Training Ablations}
\label{sec:reranker-ablation}
Table~\ref{tab:reranker-ablation} ablates the choices made when building
the reranker's training data. All variants use the same context management as
the full \method and differ only in the reranker. \emph{w/o training} uses the
base Qwen3-Reranker-0.6B. Each \emph{feedback} ablation removes one type
of feedback signal, and for each such ablation we rerun feedback
attribution, rebuild the training pairs, and retrain the reranker. The \emph{selection} ablations
change how grep actions and candidates are filtered and paired:
\emph{Random dom.} drops the relative-dominance filter of
Appendix~\ref{sec:dominant-positives}, \emph{Uniform mass} gives every
grep action the same mass, and \emph{Random negative} samples negatives
at random instead of using the base reranker's hard negatives.

\begin{table}[!htbp]
\centering
\footnotesize
\caption{Reranker training ablations on random-100. Acc is a percentage;
tokens are totals.}
\label{tab:reranker-ablation}
\setlength{\tabcolsep}{3pt}
\renewcommand{\arraystretch}{1.08}
\begin{tabular*}{\columnwidth}{@{\extracolsep{\fill}}lrrrr@{}}
\toprule
Variant & \multicolumn{3}{c}{Acc} & Tokens \\
\cmidrule(lr){2-4}
& \shortstack[r]{File\\@5} & \shortstack[r]{Module\\@10} & \shortstack[r]{Function\\@10} & (M) \\
\midrule
\method & \textbf{87.00} & \textbf{78.00} & \textbf{75.00} & 10.94 \\
w/o training & 84.00 & 76.00 & 72.00 & 11.76 \\
\midrule
w/o patch & 86.00 & 76.00 & 71.00 & 12.71 \\
w/o edit & 86.00 & 76.00 & 74.00 & \textbf{9.85} \\
w/o view/test & 84.00 & 76.00 & 70.00 & 10.12 \\
\midrule
Random dom. & 86.00 & 74.00 & 73.00 & 11.05 \\
Uniform mass & 86.00 & 76.00 & 72.00 & 10.75 \\
Random negative & \textbf{87.00} & 75.00 & 70.00 & 11.78 \\
\bottomrule
\end{tabular*}
\end{table}

Training improves accuracy over the base reranker at all three levels
while using fewer tokens. Removing patch or view/test signals causes the
largest function-level drops, so the two are complementary: patches tie
the label to the final repair, while views and tests capture locations
the agent inspected to diagnose the issue even if it never edited them.
Removing edit signals has the smallest effect, likely because
intermediate edits are often exploratory, later reverted, or made outside
the final patch.

All three selection ablations also lower function-level accuracy.
Without the dominance filter, a location the agent touched only
incidentally can become the positive. With uniform mass, grep actions
supported only by view signals weigh as much as those with patch or edit
signals. Random negatives are mostly easy to separate from the positive,
whereas hard negatives are plausible candidates that the base reranker
ranks too high. Since these variants use a similar number of tokens as
the full method, their lower accuracy does not come from a smaller search
budget.

\subsection{Context Management}
\label{sec:context-ablation}
This experiment evaluates context management separately from reranker
training. All reranked settings use the base Qwen3-Reranker-0.6B on
random-100, so any gains can be attributed to context management alone.
Table~\ref{tab:context-management} compares three groups of settings.
\emph{Plain grep} keeps grep's original order, with or without truncation
to eight matches. \emph{Fixed-size reranking} always returns the $k$
highest-ranked candidates. \emph{Adaptive retrieval} lets the number of
shown results vary during the trajectory: \emph{Optional
8$\rightarrow$16} is the expansion of Section~\ref{sec:expansion-dedup},
\emph{Unconstrained} lets the agent request any number of results, and
\emph{+ Cross-turn dedup} adds deduplication to optional expansion, which
gives the full \method context management.

\begin{table}[t]
\centering
\caption{Context management on random-100 with the base reranker. Acc
and NDCG are percentages; tokens are totals and model calls are per-task
averages. Bold marks the best NDCG and the fewest tokens and calls.}
\label{tab:context-management}
\footnotesize
\setlength{\tabcolsep}{2pt}
\renewcommand{\arraystretch}{1.08}
\begin{tabular*}{\columnwidth}{@{\extracolsep{\fill}}lrrr@{\hspace{6pt}}r@{}}
\toprule
Variant & \multicolumn{2}{c}{Function@10} & Tokens & Model \\
\cmidrule(lr){2-3}
& Acc & NDCG & (M) & calls \\
\midrule
\multicolumn{5}{@{}l}{\textit{Plain grep}} \\
Grep Only & 72.00 & 73.01 & 29.39 & 10.21 \\
Grep Only (Top-8) & 70.00 & 73.45 & 28.38 & 10.94 \\
\addlinespace[2pt]
\multicolumn{5}{@{}l}{\textit{Fixed-size reranking}} \\
Reranked Top-5 & 68.00 & 73.06 & 13.43 & 6.68 \\
Reranked Top-8 & 72.00 & \best{75.93} & 16.07 & 6.85 \\
Reranked Top-11 & 72.00 & 74.50 & 16.45 & 6.53 \\
\addlinespace[2pt]
\multicolumn{5}{@{}l}{\textit{Adaptive retrieval}} \\
Optional 8$\rightarrow$16 & 72.00 & 75.83 & 15.88 & 6.95 \\
Unconstrained & 71.00 & 74.01 & 20.50 & 7.51 \\
+ Cross-turn dedup & 72.00 & 73.45 & \best{11.76} & \best{6.52} \\
\bottomrule
\end{tabular*}
\end{table}

Even with the base reranker, Reranked Top-8 and Top-11, optional
expansion, and deduplication all match the accuracy of Grep Only with
40--56\% of its tokens and about a third fewer model calls. Truncating
Grep Only to eight matches saves few tokens and lowers
accuracy, whereas returning the top eight reranked candidates keeps
accuracy and gives the highest NDCG. Returning only five results lowers
accuracy to 68, so $k$ cannot be reduced much further. Optional expansion
matches Reranked Top-8 with slightly fewer tokens, as the agent usually
works with eight results and asks for more only when needed. Letting the
agent choose any number of results costs more tokens without improving
localization, so a small fixed number of results with one optional expansion is
a better default than leaving the choice entirely to the LLM. Adding
cross-turn deduplication cuts tokens by a further 26\% to the lowest in
the table with the same accuracy, although its NDCG is lower than with
expansion alone. With the trained reranker, the full \method reaches a
function-level NDCG of 75.76 on the same subset, as shown in the
high-effort row of Table~\ref{tab:llm-sensitivity}.

\subsection{LLM and Reasoning Sensitivity}
An agent's search effectiveness can depend on the LLM and its reasoning
budget. We therefore run the full \method on random-100 under different
settings, reported in Table~\ref{tab:llm-sensitivity}. The reasoning
sweep varies only the reasoning effort of GPT-5.4-mini among none,
medium, and high; the LLM sweep fixes high effort and compares
GPT-5.4-mini, GPT-5.6-Luna, and GPT-5.6-Terra.

\begin{table}[t]
\centering
\footnotesize
\setlength{\tabcolsep}{3pt}
\renewcommand{\arraystretch}{1.08}
\caption{LLM and reasoning sensitivity on random-100. Acc and NDCG are
percentages; tokens are totals.}
\label{tab:llm-sensitivity}
\begin{tabular*}{\columnwidth}{@{\extracolsep{\fill}}lrrrrr@{}}
\toprule
Setting & \multicolumn{2}{c}{File@5} & \multicolumn{2}{c}{Function@10} & Tokens \\
\cmidrule(lr){2-3}\cmidrule(lr){4-5}
& Acc & NDCG & Acc & NDCG & (M) \\
\midrule
\multicolumn{6}{@{}l}{\textit{Reasoning effort (GPT-5.4-mini)}} \\
None & 85.00 & 84.68 & 71.00 & 69.84 & 5.38 \\
Medium & 84.00 & 85.20 & 72.00 & 73.42 & 8.10 \\
High & 87.00 & 87.25 & 75.00 & 75.76 & 10.94 \\
\midrule
\multicolumn{6}{@{}l}{\textit{LLM (high effort)}} \\
GPT-5.4-mini & 87.00 & 87.25 & 75.00 & 75.76 & 10.94 \\
GPT-5.6-Luna & 85.00 & 87.50 & 75.00 & 77.77 & 13.95 \\
GPT-5.6-Terra & 85.00 & 87.97 & 75.00 & 77.72 & 11.41 \\
\bottomrule
\end{tabular*}
\end{table}

With high effort, all three LLMs reach the same function-level accuracy,
and the two GPT-5.6 models reach a higher function-level NDCG with more
tokens. The same tool configuration thus works across these LLMs without
changes, although we have not tested other model families.

Higher reasoning effort uses more tokens and raises function-level
accuracy from 71 to 75, while file-level accuracy changes little. Extra
reasoning therefore seems to help most once the agent has found the
right files and must refine its searches and choose among nearby
functions. Reasoning effort can thus trade tokens for function-level
accuracy, and \method remains effective at all three settings.

Appendix~\ref{app:case-studies} shows example trajectories.

\FloatBarrier

\section{Conclusion}
Because every grep result a coding agent reads stays in its context,
\method lets the agent keep writing its own grep queries over the live
working tree while it reranks the matches using the trajectory context,
returns only the top-ranked ones with an option to request more, and
shortens results that were already shown. We further propose a method
for training this reranker from trajectory feedback, which turns the
locations that agents later patch, edit, view, or test into supervision
without manual labels.

Our experiments and ablations demonstrate that ranking, bounding, and
deduplicating grep output lets agents localize and repair as well as or
better than with plain grep at substantially lower cost, and that
trajectory feedback yields a reranker that further improves localization.

\section*{Limitations}
Our evaluation mainly covers open-source Python repositories, OpenHands
agents, and GPT-family models; generalization to other languages, private
or very large codebases, agent scaffolds, model families, and SWE-bench
variants remains untested. We report one run per configuration, so the
modest resolution gain and small differences on the 100-task ablation
subset may reflect agent variability; the case studies also compare
trajectories with different queries rather than isolate ranking effects.
SWE-bench results use a lightweight repair prompt that discourages
environment setup, builds, and full test-suite runs, and may differ under
an unrestricted repair policy. Estimated cost counts LLM tokens at list
price without caching discounts and excludes reranker compute and
latency, so actual savings depend on deployment. Training labels are
behavioral proxies: agents may view or edit irrelevant code, while useful
locations may receive no later feedback. Our filters favor label precision
over coverage, and attribution weights and thresholds may not transfer
across agents. Finally, \method can only rerank candidates returned by
grep and cannot recover relevant code missed by the query; combining it
with indexed candidate generators remains unevaluated.

\bibliography{references}

@misc{husain2019codesearchnet,
  title={{CodeSearchNet} Challenge: Evaluating the State of Semantic Code Search},
  author={Husain, Hamel and Wu, Ho-Hsiang and Gazit, Tiferet and Allamanis, Miltiadis and Brockschmidt, Marc},
  howpublished={arXiv preprint arXiv:1909.09436},
  year={2019},
  url={https://arxiv.org/abs/1909.09436}
}

@inproceedings{huang2021cosqa,
  title={{CoSQA}: 20,000+ Web Queries for Code Search and Question Answering},
  author={Huang, Junjie and Tang, Duyu and Shou, Linjun and Gong, Ming and Xu, Ke and Jiang, Daxin and Zhou, Ming and Duan, Nan},
  booktitle={Proceedings of the 59th Annual Meeting of the Association for Computational Linguistics and the 11th International Joint Conference on Natural Language Processing (Volume 1: Long Papers)},
  pages={5690--5700},
  publisher={Association for Computational Linguistics},
  address={Online},
  year={2021},
  doi={10.18653/v1/2021.acl-long.442}
}

@inproceedings{li2025coir,
  title={{CoIR}: A Comprehensive Benchmark for Code Information Retrieval Models},
  author={Li, Xiangyang and Dong, Kuicai and Lee, Yi Quan and Xia, Wei and Zhang, Hao and Dai, Xinyi and Wang, Yasheng and Tang, Ruiming},
  booktitle={Proceedings of the 63rd Annual Meeting of the Association for Computational Linguistics (Volume 1: Long Papers)},
  pages={22074--22091},
  publisher={Association for Computational Linguistics},
  address={Vienna, Austria},
  year={2025},
  doi={10.18653/v1/2025.acl-long.1072}
}

@misc{anthropic2026sdk,
  author={{Anthropic}},
  title={Agent {SDK} Overview: {Claude Code} Documentation},
  year={2026},
  url={https://code.claude.com/docs/en/agent-sdk/overview},
  note={Accessed July 2026}
}

@inproceedings{jimenez2024swebench,
  title={{SWE-bench}: Can Language Models Resolve Real-World {GitHub} Issues?},
  author={Jimenez, Carlos E. and Yang, John and Wettig, Alexander and Yao, Shunyu and Pei, Kexin and Press, Ofir and Narasimhan, Karthik},
  booktitle={The Twelfth International Conference on Learning Representations (ICLR)},
  year={2024},
  url={https://arxiv.org/abs/2310.06770}
}

@misc{openai2024verified,
  author={{OpenAI}},
  title={Introducing {SWE-bench Verified}},
  year={2024},
  url={https://openai.com/index/introducing-swe-bench-verified/}
}

@inproceedings{yang2024sweagent,
  title={{SWE-agent}: Agent-Computer Interfaces Enable Automated Software Engineering},
  author={Yang, John and Jimenez, Carlos E. and Wettig, Alexander and Lieret, Kilian and Yao, Shunyu and Narasimhan, Karthik and Press, Ofir},
  booktitle={Advances in Neural Information Processing Systems},
  volume={37},
  pages={50528--50652},
  year={2024},
  doi={10.52202/079017-1601}
}

@inproceedings{wang2025openhands,
  title={{OpenHands}: An Open Platform for {AI} Software Developers as Generalist Agents},
  author={Wang, Xingyao and Li, Boxuan and Song, Yufan and Xu, Frank F. and Tang, Xiangru and Zhuge, Mingchen and Pan, Jiayi and Song, Yueqi and Li, Bowen and Singh, Jaskirat and Tran, Hoang H. and Li, Fuqiang and Ma, Ren and Zheng, Mingzhang and Qian, Bill and Shao, Yanjun and Muennighoff, Niklas and Zhang, Yizhe and Hui, Binyuan and Lin, Junyang and Brennan, Robert and Peng, Hao and Ji, Heng and Neubig, Graham},
  booktitle={The Thirteenth International Conference on Learning Representations (ICLR)},
  year={2025},
  url={https://arxiv.org/abs/2407.16741}
}

@inproceedings{zhang2024autocoderover,
  title={{AutoCodeRover}: Autonomous Program Improvement},
  author={Zhang, Yuntong and Ruan, Haifeng and Fan, Zhiyu and Roychoudhury, Abhik},
  booktitle={Proceedings of the 33rd ACM SIGSOFT International Symposium on Software Testing and Analysis (ISSTA)},
  pages={1592--1604},
  publisher={Association for Computing Machinery},
  address={New York, NY, USA},
  year={2024},
  doi={10.1145/3650212.3680384}
}

@inproceedings{chen2025locagent,
  title={{LocAgent}: Graph-Guided {LLM} Agents for Code Localization},
  author={Chen, Zhaoling and Tang, Robert and Deng, Gangda and Wu, Fang and Wu, Jialong and Jiang, Zhiwei and Prasanna, Viktor K. and Cohan, Arman and Wang, Xingyao},
  booktitle={Proceedings of the 63rd Annual Meeting of the Association for Computational Linguistics (Volume 1: Long Papers)},
  pages={8697--8727},
  publisher={Association for Computational Linguistics},
  address={Vienna, Austria},
  year={2025},
  doi={10.18653/v1/2025.acl-long.426}
}

@inproceedings{reddy2025swerank,
  title={{SweRank}: Software Issue Localization with Code Ranking},
  author={Reddy, Revanth Gangi and Suresh, Tarun and Doo, JaeHyeok and Liu, Ye and Nguyen, Xuan Phi and Zhou, Yingbo and Yavuz, Semih and Xiong, Caiming and Ji, Heng and Joty, Shafiq},
  booktitle={The Fourteenth International Conference on Learning Representations (ICLR)},
  year={2026},
  url={https://arxiv.org/abs/2505.07849}
}

@misc{reddy2025swerankplus,
  title={{SweRank+}: Multilingual, Multi-Turn Code Ranking for Software Issue Localization},
  author={Reddy, Revanth Gangi and Liu, Ye and Zhao, Wenting and Doo, JaeHyeok and Suresh, Tarun and Lee, Daniel and Xiong, Caiming and Zhou, Yingbo and Yavuz, Semih and Joty, Shafiq},
  howpublished={arXiv preprint arXiv:2512.20482},
  year={2025},
  url={https://arxiv.org/abs/2512.20482}
}

@article{wang2026greprag,
  title={Better Call Grep: Evaluating and Improving Grep-Like Lexical Retrieval for Repository-Level Code Completion},
  author={Wang, Baoyi and Wang, Xingliang and Li, Guochang and Zhi, Chen and Han, Junxiao and Zhao, Xinkui and Wang, Nan and Deng, Shuiguang and Yin, Jianwei},
  journal={Proceedings of the ACM on Software Engineering},
  volume={3},
  number={ISSTA},
  pages={1033--1055},
  year={2026},
  doi={10.1145/3832136}
}

@misc{subramanian2025keyword,
  title={Keyword Search Is All You Need: Achieving {RAG}-Level Performance without Vector Databases Using Agentic Tool Use},
  author={Subramanian, Shreyas and Akinfaderin, Adewale and Zhang, Yanyan and Singh, Ishan and Khanuja, Mani and Singh, Sandeep and Tanke, Maira Ladeira},
  howpublished={arXiv preprint arXiv:2602.23368},
  year={2025},
  url={https://arxiv.org/abs/2602.23368}
}

@misc{zeng2026logical,
  title={Rethinking Agentic {RAG}: Toward {LLM}-Driven Logical Retrieval Beyond Embeddings},
  author={Zeng, Yuqi and Deng, Qixiang and Wan, Yulei and Jiang, Ruiquan and Zheng, Xiaoqing and Huang, Xuanjing},
  howpublished={arXiv preprint arXiv:2605.27123},
  year={2026},
  url={https://arxiv.org/abs/2605.27123}
}

@misc{li2026dci,
  title={Beyond Semantic Similarity: Rethinking Retrieval for Agentic Search via Direct Corpus Interaction},
  author={Li, Zhuofeng and Zhang, Haoxiang and Wei, Cong and Lu, Pan and Nie, Ping and Lu, Yi and Bai, Yuyang and Feng, Shangbin and Zhu, Hangxiao and Zhong, Ming and Zhang, Yuyu and Xie, Jianwen and Choi, Yejin and Zou, James and Han, Jiawei and Chen, Wenhu and Lin, Jimmy and Jiang, Dongfu and Zhang, Yu},
  howpublished={arXiv preprint arXiv:2605.05242},
  year={2026},
  url={https://arxiv.org/abs/2605.05242}
}

@misc{tao2025racgsurvey,
  title={Retrieval-Augmented Code Generation: A Survey with Focus on Repository-Level Approaches},
  author={Tao, Yicheng and Li, Yuante and Qin, Yao and Liu, Yepang},
  howpublished={arXiv preprint arXiv:2510.04905},
  year={2025},
  url={https://arxiv.org/abs/2510.04905}
}

@inproceedings{lu2022reacc,
  title={{ReACC}: A Retrieval-Augmented Code Completion Framework},
  author={Lu, Shuai and Duan, Nan and Han, Hojae and Guo, Daya and Hwang, Seung-won and Svyatkovskiy, Alexey},
  booktitle={Proceedings of the 60th Annual Meeting of the Association for Computational Linguistics (Volume 1: Long Papers)},
  pages={6227--6240},
  publisher={Association for Computational Linguistics},
  address={Dublin, Ireland},
  year={2022},
  doi={10.18653/v1/2022.acl-long.431}
}

@inproceedings{zhang2023repocoder,
  title={{RepoCoder}: Repository-Level Code Completion Through Iterative Retrieval and Generation},
  author={Zhang, Fengji and Chen, Bei and Zhang, Yue and Keung, Jacky and Liu, Jin and Zan, Daoguang and Mao, Yi and Lou, Jian-Guang and Chen, Weizhu},
  booktitle={Proceedings of the 2023 Conference on Empirical Methods in Natural Language Processing},
  pages={2471--2484},
  publisher={Association for Computational Linguistics},
  address={Singapore},
  year={2023},
  doi={10.18653/v1/2023.emnlp-main.151}
}

@inproceedings{wu2024repoformer,
  title={{Repoformer}: Selective Retrieval for Repository-Level Code Completion},
  author={Wu, Di and Ahmad, Wasi Uddin and Zhang, Dejiao and Ramanathan, Murali Krishna and Ma, Xiaofei},
  booktitle={Proceedings of the 41st International Conference on Machine Learning},
  series={Proceedings of Machine Learning Research},
  volume={235},
  pages={53270--53290},
  publisher={PMLR},
  year={2024},
  url={https://proceedings.mlr.press/v235/wu24a.html}
}

@inproceedings{zhang2025hcp,
  title={Hierarchical Context Pruning: Optimizing Real-World Code Completion with Repository-Level Pretrained Code {LLMs}},
  author={Zhang, Lei and Li, Yunshui and Li, Jiaming and Xia, Xiaobo and Yang, Jiaxi and Luo, Run and Wang, Minzheng and Chen, Longze and Liu, Junhao and Qu, Qiang and Yang, Min},
  booktitle={Proceedings of the AAAI Conference on Artificial Intelligence},
  pages={25886--25894},
  publisher={AAAI Press},
  address={Philadelphia, Pennsylvania, USA},
  year={2025},
  doi={10.1609/aaai.v39i24.34782}
}

@inproceedings{zhang2025coderag,
  title={{CodeRAG}: Finding Relevant and Necessary Knowledge for Retrieval-Augmented Repository-Level Code Completion},
  author={Zhang, Sheng and Ding, Yifan and Lian, Shuquan and Song, Shun and Li, Hui},
  booktitle={Proceedings of the 2025 Conference on Empirical Methods in Natural Language Processing},
  pages={23278--23288},
  publisher={Association for Computational Linguistics},
  address={Suzhou, China},
  year={2025},
  doi={10.18653/v1/2025.emnlp-main.1187}
}

@misc{sutawika2026codescout,
  title={{CodeScout}: An Effective Recipe for Reinforcement Learning of Code Search Agents},
  author={Sutawika, Lintang and Soni, Aditya Bharat and Sriraam R R, Bharath and Gandhi, Apurva and Yassine, Taha and Vijayvargiya, Sanidhya and Li, Yuchen and Zhou, Xuhui and Zhang, Yilin and Maben, Leander Melroy and Neubig, Graham},
  howpublished={arXiv preprint arXiv:2603.17829},
  year={2026},
  url={https://arxiv.org/abs/2603.17829}
}

@misc{salemi2026grepseek,
  title={{GrepSeek}: Training Search Agents for Direct Corpus Interaction},
  author={Salemi, Alireza and Zeng, Chang and Nijasure, Atharva and Chung, Jui-Hui and Rahimi, Razieh and Diaz, Fernando and Zamani, Hamed},
  howpublished={arXiv preprint arXiv:2605.29307},
  year={2026},
  url={https://arxiv.org/abs/2605.29307}
}

@misc{liu2026swepruner,
  title={{SWE-Pruner}: Self-Adaptive Context Pruning for Coding Agents},
  author={Wang, Yuhang and Shi, Yuling and Yang, Mo and Zhang, Rongrui and He, Shilin and Lian, Heng and Chen, Yuting and Ye, Siyu and Cai, Kai and Gu, Xiaodong},
  howpublished={arXiv preprint arXiv:2601.16746},
  year={2026},
  url={https://arxiv.org/abs/2601.16746}
}

@inproceedings{wang2024rlcoder,
  title={{RLCoder}: Reinforcement Learning for Repository-Level Code Completion},
  author={Wang, Yanlin and Wang, Yanli and Guo, Daya and Chen, Jiachi and Zhang, Ruikai and Ma, Yuchi and Zheng, Zibin},
  booktitle={Proceedings of the 47th IEEE/ACM International Conference on Software Engineering (ICSE)},
  pages={1140--1152},
  year={2025},
  doi={10.1109/ICSE55347.2025.00014}
}

@inproceedings{liu2026agenticr,
  title={{Agentic-R}: Learning to Retrieve for Agentic Search},
  author={Liu, Wenhan and Ma, Xinyu and Zhu, Yutao and Li, Yuchen and Shi, Daiting and Yin, Dawei and Dou, Zhicheng},
  booktitle={Findings of the Association for Computational Linguistics: ACL 2026},
  pages={15987--16005},
  publisher={Association for Computational Linguistics},
  address={San Diego, California, United States},
  year={2026},
  doi={10.18653/v1/2026.findings-acl.785}
}

@inproceedings{zhou2026lrat,
  title={Learning to Retrieve from Agent Trajectories},
  author={Zhou, Yuqi and Dai, Sunhao and Qu, Changle and Pang, Liang and Xu, Jun and Wen, Ji-Rong},
  booktitle={Proceedings of the 49th International ACM SIGIR Conference on Research and Development in Information Retrieval},
  pages={2544--2555},
  publisher={Association for Computing Machinery},
  address={Melbourne, VIC, Australia},
  year={2026},
  doi={10.1145/3805712.3809675}
}

@misc{zhang2025qwen3embedding,
  title={{Qwen3} Embedding: Advancing Text Embedding and Reranking Through Foundation Models},
  author={Zhang, Yanzhao and Li, Mingxin and Long, Dingkun and Zhang, Xin and Lin, Huan and Yang, Baosong and Xie, Pengjun and Yang, An and Liu, Dayiheng and Lin, Junyang and Huang, Fei and Zhou, Jingren},
  howpublished={arXiv preprint arXiv:2506.05176},
  year={2025},
  url={https://arxiv.org/abs/2506.05176}
}

@article{robertson2009bm25,
  title={The Probabilistic Relevance Framework: {BM25} and Beyond},
  author={Robertson, Stephen and Zaragoza, Hugo},
  journal={Foundations and Trends in Information Retrieval},
  volume={3},
  number={4},
  pages={333--389},
  year={2009},
  doi={10.1561/1500000019}
}

@misc{openai2024embedding,
  title={New Embedding Models and {API} Updates},
  author={{OpenAI}},
  year={2024},
  url={https://openai.com/index/new-embedding-models-and-api-updates/}
}

@misc{anthropic2026context,
  title={How {Claude Code} Works},
  author={{Anthropic}},
  year={2026},
  url={https://code.claude.com/docs/en/how-claude-code-works}
}

@misc{openai2026codexloop,
  title={Unrolling the {Codex} Agent Loop},
  author={{OpenAI}},
  year={2026},
  url={https://openai.com/index/unrolling-the-codex-agent-loop/}
}

@article{trofimova2025openhandstrajs,
  title={{OpenHands} Trajectories with {Qwen3-Coder-480B-A35B-Instruct}},
  author={Trofimova, Maria and Shevtsov, Anton and Badertdinov, Ibragim and Pyaev, Konstantin and Karasik, Simon and Golubev, Alexander},
  journal={Nebius Blog},
  year={2025},
  url={https://nebius.com/blog/posts/openhands-trajectories-with-qwen3-coder-480b}
}

@misc{ahmad2026openswetraces,
  title={{Open-SWE-Traces}: Advancing Dual-Mode Multilingual Distillation for Software Engineering Agents},
  author={Ahmad, Wasi Uddin and Ludwig, Nikolai and Majumdar, Somshubra and Ginsburg, Boris},
  year={2026},
  howpublished={arXiv preprint arXiv:2606.16038},
  url={https://arxiv.org/abs/2606.16038}
}

@misc{ahmad2026swezerotohero,
  title={From {SWE-ZERO} to {SWE-HERO}: Execution-free to Execution-based Fine-tuning for Software Engineering Agents},
  author={Ludwig, Nikolai and Ahmad, Wasi Uddin and Majumdar, Somshubra and Ginsburg, Boris},
  year={2026},
  howpublished={arXiv preprint arXiv:2604.01496},
  url={https://arxiv.org/abs/2604.01496}
}

@inproceedings{suresh2025cornstack,
  title={{CoRNStack}: High-Quality Contrastive Data for Better Code Retrieval and Reranking},
  author={Suresh, Tarun and Reddy, Revanth Gangi and Xu, Yifei and Nussbaum, Zach and Mulyar, Andriy and Duderstadt, Brandon and Ji, Heng},
  booktitle={The Thirteenth International Conference on Learning Representations (ICLR)},
  year={2025},
  url={https://arxiv.org/abs/2412.01007}
}

@inproceedings{gupta2025sacl,
  title={{SACL}: Understanding and Combating Textual Bias in Code Retrieval with Semantic-Augmented Reranking and Localization},
  author={Gupta, Dhruv and Lakshmy, Gayathri Ganesh and Xie, Yiqing},
  booktitle={Findings of the Association for Computational Linguistics: EMNLP 2025},
  pages={25052--25065},
  publisher={Association for Computational Linguistics},
  address={Suzhou, China},
  year={2025},
  doi={10.18653/v1/2025.findings-emnlp.1365}
}
\clearpage
\appendix
\raggedbottom
\section{Method Details}
\label{app:method-details}

\subsection{Input and Output Construction}
\label{app:reranker-inputs}
The query combines the issue, the immediately preceding
assistant--tool--observation turn, the current assistant response, and the
current grep command. Each document contains \texttt{File}, \texttt{Line},
\texttt{Kind}, and \texttt{Matched text}, with the matched text expanded to
its surrounding source window. Training and serving use the same Qwen3
instruction--query--document template. These scoring inputs are separate
from the search output shown to the agent. Figure~\ref{fig:prompt} gives
an example.

\begin{figure}[H]
\centering
\begin{tcolorbox}[
  enhanced,
  colback=agA!1,
  colframe=agA!32,
  colbacktitle=agA!12,
  coltitle=agA!85!black,
  title={\strut Query\hfill{\normalfont\scriptsize one per grep action}},
  fonttitle=\bfseries\small,
  arc=2pt, boxrule=0.4pt,
  left=4pt, right=4pt, top=3pt, bottom=3pt,
  before skip=0pt, after skip=3pt]
\footnotesize\ttfamily\raggedright
Issue / task:\\
LRUCache.clear() leaves aliases in \_aliases.\\[2pt]
Previous tool step:\\
assistant response: Inspect clear and alias removal.\\
tool: locbench\_grep\\
command: grep -rn 'def clear' --include 'src/cache/*.py'\\
output: src/cache/store.py:88:def clear(self):\\[2pt]
Current assistant response:\\
Find callers that invalidate aliases.\\[2pt]
Current grep command:\\
grep -rn 'invalidate\_alias' --include 'src/cache/*.py'
\end{tcolorbox}

\begin{tcolorbox}[
  enhanced,
  colback=agB!1,
  colframe=agB!32,
  colbacktitle=agB!12,
  coltitle=agB!85!black,
  title={\strut Document\hfill{\normalfont\scriptsize one grep candidate}},
  fonttitle=\bfseries\small,
  arc=2pt, boxrule=0.4pt,
  left=4pt, right=4pt, top=3pt, bottom=3pt,
  before skip=0pt, after skip=2pt]
\footnotesize\ttfamily\raggedright
File: src/cache/manager.py\\
Line: 123-124\\
Kind: chunk\\
Matched text:\\
def invalidate\_alias(self, key):\\
\hspace*{1em}self.\_aliases.pop(key, None)
\end{tcolorbox}
\caption{Example reranker inputs: trajectory context forms the query;
candidate metadata and source code form the document.}
\Description{Two vertically stacked cards show an exact-format reranker query
and document for a cache-invalidation search.}
\label{fig:prompt}
\end{figure}

On first exposure, the tool shows a chunk's source window. Repeat notes
retain its location, previous exposure count, current rank, and reranker
score, allowing the agent to reopen the code if needed.

\subsection{Trajectory Processing}
\label{sec:traj-processing}
\paragraph{Sources and decontamination.}
We mine OpenHands trajectories from SWE-rebench
OpenHands~\cite{trofimova2025openhandstrajs},
Open-SWE-Traces~\cite{ahmad2026openswetraces}, and SWE-Hero
OpenHands~\cite{ahmad2026swezerotohero}. Each trajectory records the
issue, all assistant messages, tool calls, and observations, and the
final patch. Before labeling, we drop every trajectory from 176 excluded
repositories, covering all LocBench repositories and those of SWE-bench
Verified and Lite. Filtering by repository rather than by task ensures
the reranker never sees evaluation code.

\paragraph{Action extraction.}
We pair each tool call with its observation and recover the shell
command and working directory. Calls invoking a grep-family tool
(\texttt{grep}, \texttt{rg}, \texttt{ag}, \texttt{ack}, and variants)
are kept; those that grep another program's piped output are discarded.
The observation is parsed in order into candidates: \texttt{path:line}
entries become line candidates, and bare paths (e.g., from
\texttt{grep -l}) are resolved to their matching source lines. After
removing echoed commands and duplicates, we keep actions with at least
two candidates. The pool thus matches what the agent actually saw.

\paragraph{Signal matching.}
Feedback is attached to individual lines; touching the same file alone
never suffices. Except for the final patch, signals must occur within
five messages of the grep.
\begin{itemize}[leftmargin=*,itemsep=1pt,topsep=2pt]
\item \textbf{Patch/Edit.} The candidate line must equal a changed line
in a final-patch hunk or in a later \texttt{str\_replace} edit of the same
file. Unchanged context does not count, and patch hunks longer than 70
lines are ignored.
\item \textbf{View.} A later file view must cover the candidate line, or
the next assistant message must cite a line range covering it.
\item \textbf{Test.} A later test command must mention a function, class,
or test name extracted from the candidate text.
\end{itemize}

\paragraph{Source windows.}
Each retained candidate is rendered as an 11-line window centered on the
match, read from the repository at the trajectory's base commit;
candidates whose source cannot be recovered are dropped.

\paragraph{Statistics and split.}
The dataset contains 11,706 pairs from 4,752 grep actions. Splitting by
action yields 11,589 training and 117 held-out pairs, keeping pairs from
the same search together.

\subsection{Dominant Positives}
\label{sec:dominant-positives}
A grep action can yield many plausible candidates, so we keep a single positive
per action. Candidates are sorted by feedback score, with ties broken by the
original grep order. Let $d^+$ be the highest-scoring candidate. An action is
kept only if
\begin{equation}
\begin{aligned}
 |C_t|&\ge5,\qquad u(d^+)\ge0.8,\\
 u(d^+)&\ge3\max_{d\in C_t\setminus\{d^+\}}u(d).
\end{aligned}
\end{equation}
The minimum pool size removes trivial actions, the minimum score removes
actions supported only by weak evidence, and the $3\times$ margin keeps only
actions with one clear target. Positives must be non-empty executable source
lines; test, documentation, build, debug, configuration, and metadata files
are excluded.

\subsection{Pair Construction}
\label{sec:pair-construction}
Hard negatives are candidates the base reranker ranks above the positive:
\begin{equation}
 \operatorname{rank}_{\mathrm{base}}(d_i^-)
 <
 \operatorname{rank}_{\mathrm{base}}(d_i^+).
\end{equation}
We filter out pairs whose two windows lie in the same file
and overlap by more than 30\%, narrow clusters of candidates within one action,
pairs that would promote the positive from a very low base rank, and
documentation or docstring positives.

\subsection{Reranker Training and Serving}
\label{app:reranker-training}
We fine-tune Qwen3-Reranker-0.6B~\cite{zhang2025qwen3embedding} for one
epoch on a single NVIDIA B200 with AdamW, a learning rate of
$2\times10^{-6}$, BF16, batch size 32, cached-loss mini-batches of 8,
one hard negative per pair, and a maximum sequence length of 1,280 tokens.
At inference, the reranker is served through the vLLM \texttt{/score}
endpoint.

For feedback attribution, we set
$(w_P,w_E,w_V,w_T)=(10,5,1,1)$ and $\lambda=0.5$, tuned on the training
trajectories. For action balancing, grep actions whose positive has only
view signals have mass 0.5, and all other grep actions, with patch, edit,
test, or mixed signals, have mass 1.0. \S\ref{sec:reranker-ablation} ablates the individual
signals.

\subsection{Artifact Licenses and Release Scope}
\label{app:artifact-licenses}
\paragraph{Licenses and release scope.}
Our public release contains only code and configuration files; it does
not include model weights, training pairs, raw trajectories, or execution
logs. We reviewed the relevant upstream licenses. OpenHands uses the MIT
license,\footnote{\url{https://github.com/OpenHands/OpenHands/blob/main/LICENSE}}
and Qwen3-Reranker-0.6B uses Apache-2.0.\footnote{\url{https://huggingface.co/Qwen/Qwen3-Reranker-0.6B}}
The SWE-rebench OpenHands, Open-SWE-Traces, and SWE-Hero OpenHands
trajectory datasets are distributed under CC BY 4.0.\footnote{Dataset
license declarations: \url{https://huggingface.co/datasets/nebius/SWE-rebench-openhands-trajectories},
\url{https://huggingface.co/datasets/nvidia/Open-SWE-Traces}, and
\url{https://huggingface.co/datasets/nvidia/SWE-Hero-openhands-trajectories}.}
Third-party artifacts remain subject to their original licenses and
attribution requirements, including those of underlying repositories.

\newpage
\section{Experimental Details}
\label{app:experimental-details}

\subsection{Baseline Configurations}
\label{app:baseline-configurations}
All agent-based settings use the OpenHands~\cite{wang2025openhands}
scaffold and differ in their repository-search tool. \emph{Grep Only}
returns matches in grep's original order without reranking, expansion,
or deduplication and is the reference for cost comparisons.

\paragraph{LocBench v1.}
We compare single-pass retrievers with agents that search interactively:
\begin{itemize}
  \item \textbf{Single-pass retrieval:}
  \begin{itemize}
    \item \emph{BM25 Sparse Retrieval}~\cite{robertson2009bm25}, an indexed
    lexical baseline;
    \item \emph{OpenAI Dense Retrieval}, using
    Text-Embedding-3-Large~\cite{openai2024embedding};
    \item \emph{Qwen3 Dense Retrieval}, using
    Qwen3-Embedding-8B~\cite{zhang2025qwen3embedding};
    \item \emph{Qwen3 Dense + Rerank (0.6B)}, which reranks Qwen3 dense
    candidates with Qwen3-Reranker-0.6B~\cite{zhang2025qwen3embedding};
    \item \emph{SweRank}~\cite{reddy2025swerank}, a supervised issue
    localizer trained from issue--location pairs.
  \end{itemize}
  \item \textbf{OpenHands agents:}
  \begin{itemize}
    \item \emph{Grep Only}, the plain-grep baseline defined above;
    \item \emph{Grep Only (Top-8)}, which truncates each result list
    to its first eight matches without reranking;
    \item \emph{Qwen3 Dense}, which replaces grep with a
    Qwen3-Embedding-8B search tool;
    \item \emph{\method}, which combines grep with the feedback-trained
    reranker, optional expansion, and cross-turn deduplication.
  \end{itemize}
\end{itemize}

\paragraph{SWE-bench Verified.}
We compare \emph{Grep Only}, \emph{BM25 Search}, \emph{Qwen3 Dense Search},
and \emph{\method} under the same OpenHands repair scaffold. BM25 Search
and Qwen3 Dense Search replace grep with indexed sparse retrieval and
Qwen3-Embedding-8B retrieval, respectively. \emph{SweRank + One-Shot
Repair}~\cite{reddy2025swerank} instead passes the predicted locations to
one LLM patch-generation call.

\subsection{Metric Definitions and Cost Accounting}
\label{app:metric-definitions}
LocBench measures localization at the file, module, and function level.
Let $G_i$ be the gold locations for task $i$, $L_i^k$ the top-$k$ retrieved
locations, and $y_{i,r}$ the relevance of the result at rank $r$. Accuracy
counts a task as correct only if every gold location appears in the
top-$k$ results:
\begin{equation}
 \operatorname{Acc}@k = \frac{1}{N}\sum_{i=1}^{N}
 \mathbb{I}[G_i\subseteq L_i^k].
\end{equation}
NDCG rewards ranking relevant locations higher:
\begin{equation}
\begin{aligned}
 \operatorname{DCG}_i@k
 &=\sum_{r=1}^{k}\frac{y_{i,r}}{\log_2(r+1)},\\
 \operatorname{NDCG}@k&=\frac{1}{N}\sum_{i=1}^{N}
 \frac{\operatorname{DCG}_i@k}{\operatorname{IDCG}_i@k},
\end{aligned}
\end{equation}
where $\operatorname{IDCG}_i@k$ is the DCG of the ideal ranking. We report
File@5, Module@10, and Function@10 throughout. Ablations use the same
fixed random subset of 100 LocBench tasks in every setting.

For SWE-bench Verified, resolution is the fraction of tasks whose
generated patch passes all executable evaluation tests:
\begin{equation}
 \operatorname{Resolution}=\frac{1}{N}\sum_{i=1}^{N}
 \mathbb{I}[\operatorname{tests}(i)=\operatorname{pass}].
\end{equation}

For agent-based methods, we report estimated cost per task, total
tokens, and model and tool calls. Single-pass retrievers do not run an agent, so we do
not report agent cost for them. A model call is one OpenHands LLM
invocation; a tool call is one invocation of the repository-search tool
(grep, \method, BM25, or dense search). One model call can issue several
tool calls.

On both benchmarks, cost per task is computed from API-reported prompt and
completion tokens at the \texttt{gpt-5.4-mini} list price at the time of
writing: \$0.75/M input and \$4.50/M output
tokens\footnote{\url{https://openai.com/api/pricing/}}. We apply the same
accounting without prompt-caching discounts to all methods. This may
overestimate actual API charges and excludes reranker compute and latency.

\subsection{Agent Configuration}
\label{app:agent-configuration}
Unless otherwise noted, all agent and patch-generation calls use
\texttt{gpt-5.4-mini} with high reasoning effort, served on Microsoft
Azure. The agent may take at most 20 steps on LocBench and 50 turns on
SWE-bench Verified.

We replace the default OpenHands SWE-bench
prompt\footnote{\url{https://github.com/OpenHands/benchmarks/tree/main/benchmarks/swebench}}
with a lighter prompt that discourages environment setup, builds,
reproduction scripts, and full test-suite runs, so that repository search
accounts for more of the difference between settings. Our SWE-bench scores
are controlled comparisons under this shared lightweight repair policy
and are lower than those of an unrestricted OpenHands agent.

\subsection{Retrieval Implementation}
\label{app:retrieval-implementation}
Grep is implemented in Python and searches the live working tree. Indexed
methods follow the protocol of LocAgent~\cite{chen2025locagent}: BM25,
OpenAI dense, Qwen3 dense, and dense-plus-rerank all index function-level
chunks. LocBench provides these chunks; for SWE-bench, we build them from
the checked-out repository revision before the agent starts. Qwen3 Dense
Search therefore queries an index built before the trajectory and does
not see the agent's edits.

For SweRank~\cite{reddy2025swerank}, we use the 7B
\textsc{SweRankEmbed}\allowbreak-\textsc{Large} embedder with the 7B
\textsc{SweRankLLM}\allowbreak-\textsc{Small} ranker.

\newpage
\section{Agent and Tool Prompts}
\label{app:prompts}

This appendix gives the prompt templates used in the OpenHands experiments.
Instance-specific fields are replaced by placeholders such as
\texttt{<ISSUE>}, \texttt{<REPO\_PATH>}, and \texttt{<MAX\_ITERATIONS>}. For tools,
we show only the grep and reranked-grep interfaces.

\newtcblisting{promptbox}[2][]{
  enhanced,
  breakable,
  listing only,
  listing engine=listings,
  colback=agA!1,
  colframe=agA!32,
  colbacktitle=agA!12,
  coltitle=agA!85!black,
  title={\strut #2},
  fonttitle=\bfseries\small,
  arc=2pt,
  boxrule=0.4pt,
  left=6pt,
  right=6pt,
  top=5pt,
  bottom=5pt,
  before skip=3pt,
  after skip=6pt,
  listing options={
    basicstyle=\ttfamily\scriptsize,
    breaklines=true,
    breakautoindent=false,
    breakindent=0pt,
    columns=fullflexible,
    keepspaces=true,
    showstringspaces=false
  },
  #1
}

\newtcblisting{toolbox}[2][]{
  enhanced,
  breakable,
  listing only,
  listing engine=listings,
  colback=agB!1,
  colframe=agB!32,
  colbacktitle=agB!12,
  coltitle=agB!85!black,
  title={\strut #2},
  fonttitle=\bfseries\small,
  arc=2pt,
  boxrule=0.4pt,
  left=6pt,
  right=6pt,
  top=5pt,
  bottom=5pt,
  before skip=3pt,
  after skip=6pt,
  listing options={
    basicstyle=\ttfamily\scriptsize,
    breaklines=true,
    breakautoindent=false,
    breakindent=0pt,
    columns=fullflexible,
    keepspaces=true,
    showstringspaces=false
  },
  #1
}

\subsection{LocBench Localization Prompt}
\begin{promptbox}{LocBench OpenHands localization prompt template}
You are solving a LocBench code-localization task. The issue below describes a bug or requested change.
You do not see the full repository directly; you only see candidate code chunks returned by the LocBench tools.
Your job is to identify which observed chunks are most likely to need inspection or modification.
You have at most <MAX_TOOL_STEPS> OpenHands steps total, including tool calls and the final answer.
Use the early steps for targeted searches; reserve the last step for the final JSON answer.
Hard rule: your final available step must be a final answer, not a tool call.
If you are unsure whether another tool call will fit in the remaining budget, stop searching and return JSON.
If the step budget is exhausted without a final JSON answer, the task is counted as failed.
On the final step, return the best ranked_chunk_ids observed so far, even if the ranking is imperfect.
Use targeted searches for function/class names, error messages, API names, paths, and distinctive terms from the issue.
You may issue multiple independent grep searches in parallel in one decision;
do not serialize independent hypotheses just because results are reranked.
Use include only after observing a relevant path: it accepts one Python fnmatch
file glob such as '*.py' or 'pkg/*.py', not shell brace expansion or a
comma-separated list. Do not use patterns such as '*.{py,ts}'; omit include
when unsure. If an include-filtered search is empty, retry the same pattern
without include before changing the pattern. After another empty result, prefer
a new distinctive identifier from the issue or observed code instead of merely
trying broad synonyms.
Finish as soon as you have enough evidence instead of exhausting the tool budget.
You must not edit files or use filesystem tools.
Only rank candidate chunk ids that appear in tool observations. Do not invent chunk ids.
Return at most 10 ranked_chunk_ids, ordered from most likely to least likely.
Return fewer ids if fewer observed chunks are relevant.
Use `locbench_grep` to inspect candidate chunks.
When done, use the finish tool or final message with JSON only. Do not include prose, Markdown, or explanations:
{"ranked_chunk_ids": ["..."]}

Issue:
<ISSUE>
\end{promptbox}

\subsection{SWE-bench Repair Prompt}
Our initial SWE-bench prompt was inherited from the default OpenHands SWE-bench
prompt template,\footnote{\url{https://github.com/OpenHands/benchmarks/blob/main/benchmarks/swebench/prompts/default.j2}} but we found that it encouraged substantial effort on
environment setup, builds, reproduction scripts, and broad tests, which made
retrieval-interface differences harder to isolate. We therefore use the
following lightweight prompt for the reported SWE-bench runs.

\begin{promptbox}{SWE-bench lightweight repair prompt template}
You have access to a Python code repository in <REPO_PATH>. Consider this SWE-bench issue:

<issue_description>
<ISSUE>
</issue_description>

Implement the minimal non-test code change needed to satisfy the issue. The test-file changes described by the issue, if any, are already handled externally; do not edit tests unless the issue explicitly requires changing non-generated test support code.

The development environment and dependencies should already be available. Your budget is at most <MAX_ITERATIONS> agent iterations, but aim to finish much earlier.

Work style:

- Start from the issue text and form a compact localization hypothesis.
- Prefer the available code-localization tools and focused file reads over broad terminal exploration. If a specialized retrieval/search tool is available, use it for code discovery and refine the query or path filter when evidence is weak.
- Inspect only the code needed to decide and patch. Prefer small line ranges around likely symbols, error messages, or ranked results.
- Make a focused patch in the most likely non-test file(s).
- Verify cheaply if useful, then finish.

Hard limits to avoid wasting tokens and time:

- Do not run broad repository setup, dependency installation, editable installs, or package builds. In particular, do not run `pip install -e .`, `python setup.py build_ext --inplace`, `python -m build`, `tox`, or broad `pytest` suites.
- Do not run setup/build/install commands merely to make imports or full tests work. If a targeted check cannot run because the repository needs a build or missing dependency, stop that verification path and rely on code inspection plus a narrow syntax/import check when possible.
- Do not create a reproduction script unless it is very small, directly exercises the suspected function, and avoids package builds or large test discovery. If runtime dependencies are missing, do not repair/install the environment and do not spend many turns building surrogate reproductions. Use at most one small language-level sanity check, then patch from source evidence and finish.
- Do not read whole large files or dump large command output. Avoid recursive `ls`, broad `find`, broad `grep`, and ad-hoc scripts that print many matches. Prefer targeted searches, ranked results, and small file views.
- Do not repeatedly search for the same concept. If two or three good locations agree, inspect and patch instead of continuing broad exploration.

Allowed checks:

- Small `python -m py_compile path/to/file.py`, syntax checks, or tiny inline Python snippets that import only the modified module when this is cheap.
- A single targeted test file/function only if it does not trigger package build/install and is likely to run quickly.
- `git diff` and focused file reads for final review.

You may choose the exact approach. If evidence is strong, patch directly without exhaustive exploration. If evidence is weak, do one or two focused retrieval/search refinements. Your final answer should summarize the change and any verification performed or intentionally skipped.
\end{promptbox}

For the reranked-grep SWE-bench variant, the runner appends the following
policy block to the lightweight repair prompt.

\begin{promptbox}{Appended SWE-bench reranked-grep search policy}
<reranked_grep_search_policy>
Use `code_rag_grep_reranker` for code localization instead of raw
grep/rg/find/git-grep. It returns issue-aware ranked matches to help you quickly locate relevant code; default calls
return matching lines only. Add context in the same call only when needed via
`view_top_n`, `before`, and `after` (e.g. `view_top_n=1`, `before=20`,
`after=40`; at most view_top_n=3, before=40, after=80).

When one terminal grep would search multiple roots, use `path_filters` in one
reranker call instead of splitting it into several searches.

Keep searches focused and finish quickly. Do not sweep many files with large context windows, never set `view_top_n` above
`expanded_top_k`, and use `use_more_evidence=true` only when default results
are insufficient. Once evidence is strong and comprehensive, patch, run a cheap check if useful,
and call the finish tool.

Do not use terminal grep/rg/git-grep for code discovery. Avoid terminal
sed/head/cat or ad-hoc Python reads just to follow reranker hits. Avoid search/read loops.
Do not run large builds, `setup.py build_ext`, or broad test suites; use only
small targeted checks when useful. If project runtime dependencies are missing,
do not repair/install the environment and do not spend many turns building
surrogate reproductions. Use at most one small language-level sanity check,
then patch from source evidence and finish.
</reranked_grep_search_policy>
\end{promptbox}

\subsection{Grep and Reranked-Grep Tool Templates}
\begin{toolbox}{LocBench reranked-grep tool template}
Tool name: locbench_grep

Description:
Search a fixed lexical pool of exactly <CANDIDATE_K> candidates, rerank it, and
return the top <DEFAULT_TOP_K> results by default. Use use_more_evidence only in
rare cases where those <DEFAULT_TOP_K> results leave insufficient evidence; it
returns <EXPANDED_TOP_K> reranked results. In nearly all cases, use the default
<DEFAULT_TOP_K> results. Independent grep calls may be issued in parallel.

Action fields:
pattern: Regex or literal pattern to search inside the LocBench candidate corpus.
include: Optional single Python fnmatch file glob, such as '*.py' or 'pkg/*.py'.
Brace expansion and multi-glob syntax are unsupported: do not use '*.{py,ts}' or
comma-separated extensions; omit include when unsure.
use_more_evidence: Return <EXPANDED_TOP_K> rather than the default
<DEFAULT_TOP_K> reranked results only in rare cases where the default results
leave insufficient evidence.

Observation:
{"count": <NUMBER_OF_MATCHING_CANDIDATES>, "matches": [
  {"chunk_id": "...", "file_path": "...", "symbol": "...", "start_line": <N>, "end_line": <N>, "match_count": <N>, "snippet": "..."}
]}
\end{toolbox}

\begin{toolbox}{SWE-bench reranked-grep tool template}
Tool name: code_rag_grep_reranker

Description:
Search local source files and rerank a fixed lexical pool of 200 matching lines
using an externally managed vLLM reranker. It returns 8 matches by default;
set use_more_evidence only when 16 matches are needed. By default the tool
returns ranked matching lines without extra context. To receive context around
the leading matches in the same call, explicitly set view_top_n, before, and
after; this replaces terminal combinations such as `grep ... | head` followed
by a small `sed -n`. Search results are ordered by issue-aware relevance and
may include a compact scope=class/function hint. The tool never loads a
reranker model in the agent container.

Action fields:
pattern: Optional regular expression. Leave empty to rank broad code candidates
for the issue.
path_filter: Optional single substring that matching paths must contain.
path_filters: Optional list of path substrings/search roots; matches from any
listed root are included. Use it when one terminal grep would have searched
several roots.
view_top_n: Number of top-ranked matches for which to include bounded source
context in the same call. The default is 0 (matching lines only); requests
above expanded_top_k are truncated.
before: Context lines before each viewed match; defaults to 40 and is capped at
160.
after: Context lines after each viewed match; defaults to 60 and is capped at
160.
use_more_evidence: Return 16 rather than 8 reranked matches only when the
default evidence is insufficient. Prefer refining pattern or path filters first.

Observation:
<rank> <path>:<line> scope=<class/function>: <matched line>
<optional bounded source window or repeat signal>

The structured observation also records:
{"results": [{"path": "...", "line": <N>, "text": "...", "scope": "..."}], "endpoint": "<VLLM_ENDPOINT>"}
\end{toolbox}

The reranker's query and candidate format are described in
Appendix~\ref{app:reranker-inputs}.

\newpage
\section{Case Studies}
\label{app:case-studies}
We present two cases (Table~\ref{tab:case-study-summary}). The LocBench
\textit{Dask} case compares Grep Only with the full \method and shows how
reranking changes which evidence the agent sees. The SWE-bench Verified
\textit{Django} case keeps \method's context management fixed and compares the base
reranker with the feedback-trained reranker, showing how training moves a
location that the agent can edit to the top.

\begin{table}[H]
\centering
\caption{Case study summary. Outcome is function-level accuracy on
LocBench and resolution on SWE-bench Verified; tokens and calls are totals
for each task.}
\label{tab:case-study-summary}
\footnotesize
\setlength{\tabcolsep}{3pt}
\renewcommand{\arraystretch}{1.08}
\begin{tabular*}{\columnwidth}{@{\extracolsep{\fill}}llrrr@{}}
\toprule
Method & Outcome & Tokens & \multicolumn{2}{c}{Calls} \\
\cmidrule(lr){4-5}
& & & Model & Tool \\
\midrule
\multicolumn{5}{@{}l}{\textit{LocBench: Dask}} \\
Grep Only & Correct & 1.37M & 21 & 23 \\
\method & Correct & 83.4k & 5 & 12 \\
\midrule
\multicolumn{5}{@{}l}{\textit{SWE-bench Verified: Django}} \\
Base reranker & Unresolved & 712.2k & 21 & 11 \\
Feedback-trained & Resolved & 395.7k & 15 & 6 \\
\bottomrule
\end{tabular*}

\end{table}

\paragraph{Case 1: Dask ordering on LocBench.}
Dask issue 11303 reports a suboptimal task ordering for an xarray
rechunk/groupby/cohorts workload. The relevant code is in Dask's
graph-ordering heuristics, not in the user-facing groupby call.

\begin{tcolorbox}[
  enhanced,breakable,
  colback=gray!2,colframe=black!25,colbacktitle=black!5,coltitle=black,
  boxrule=0.4pt,arc=2pt,left=5pt,right=5pt,top=4pt,bottom=4pt,
  title={Grep Only output},
  fonttitle=\bfseries\small
]
{
\textbf{Command}
\texttt{grep -R -n --include='*.py' "priority" .}

\medskip
\textbf{Output (top 3)}
\scriptsize
\begin{enumerate}[leftmargin=1.2em,itemsep=1pt,topsep=2pt]
\item \texttt{\detokenize{dask/base.py::annotate}}\\
\textit{matched:} \texttt{All tasks within array A should have priority 100 and be retried 3 times}
\item \texttt{\detokenize{dask/config.py::update}}\\
\textit{matched:} \texttt{priority: Literal["old", "new", "new-defaults"] = "new"}
\item \texttt{\detokenize{dask/layers.py::SimpleShuffleLayer.__init__}}\\
\textit{matched:} \texttt{\# We address this by manually setting a high "priority" to the}
\end{enumerate}
}
\end{tcolorbox}

\begin{tcolorbox}[
  enhanced,breakable,
  colback=gray!2,colframe=black!25,colbacktitle=black!5,coltitle=black,
  boxrule=0.4pt,arc=2pt,left=5pt,right=5pt,top=4pt,bottom=4pt,
  title={\method output},
  fonttitle=\bfseries\small
]
{
\textbf{Command}
\texttt{grep-rerank -E "critical path|crit\_path|}\\
\texttt{reachable\_hull|runnable|ready" dask/order.py}

\medskip
\textbf{Output (top 3)}
\scriptsize
\begin{enumerate}[leftmargin=1.2em,itemsep=1pt,topsep=2pt]
\item \texttt{\detokenize{dask/order.py::order._build_get_target}} \hfill score 0.790\\
\textit{matched:} \texttt{\# We're not considering runnable\_hull because if there was a}
\item \texttt{\detokenize{dask/order.py::order._build_get_target.get_target}} \hfill score 0.790\\
\textit{matched:} \texttt{\# We're not considering runnable\_hull because if there was a}
\item \texttt{\detokenize{dask/order.py::order.add_to_result}} \hfill score 0.688\\
\textit{matched:} \texttt{nonlocal crit\_path\_counter}
\end{enumerate}
}
\end{tcolorbox}

Both searches target task ordering, but they return very different evidence.
Grep Only returns files that merely contain the word ``priority'', such as
annotations, configuration updates, and shuffle priorities. The \method search
is narrower but still matches several locations in \texttt{dask/order.py}, and
the reranker places target selection, runnable-set handling, and result
construction above less central helpers. The agent can then inspect the
scheduler's decision points directly instead of spending turns on unrelated
matches, and it finishes with 83.4k instead of 1.37M tokens. The two agents
issue different queries, so this comparison shows the effect on the whole
trajectory rather than a controlled comparison of the ranking of a single
query.

\paragraph{Case 2: Django window functions on SWE-bench Verified.}
Django issue 13449 reports that \texttt{Lag()} over a \texttt{DecimalField}
crashes on SQLite. \texttt{Lag} identifies the failing feature, but the fix
belongs in the SQLite-specific compilation step, where the numeric result of
the window expression must be cast without casting the inner expression too
early.

With the base reranker, the top result is the declaration of \texttt{Lag}.
With the feedback-trained reranker, the top result is
\texttt{SQLiteNumericMixin.as\_sqlite}, which already implements the
SQLite-specific numeric cast. The agent adapts this existing mechanism,
resolves the issue, and uses 44.4\% fewer tokens than the base-reranker run,
which fails. The two runs issue different first queries, so this case does not
isolate the effect of the reranker weights; it illustrates the end-to-end
behavior of the agent with the trained reranker.

\FloatBarrier

\end{document}